\documentclass[onecolumn,superscriptaddress,longbibliography]{revtex4-2}
\usepackage{graphicx,amsmath,amssymb,bm}
\usepackage{xcolor}
\definecolor{navy}{HTML}{000080}
\usepackage[colorlinks=true,linkcolor=navy,citecolor=navy,urlcolor=navy,filecolor=navy]{hyperref}

\newcommand{\ket}[1]{|#1\rangle}
\newcommand{\bra}[1]{\langle #1|}
\newcommand{\Tr}{\mathrm{Tr}}
\newcommand{\id}{\mathbb{I}}

\newcommand{\Fig}[2][]{\hyperref[#2]{Fig.~\ref*{#2}#1}}
\newcommand{\Sec}[1]{\hyperref[#1]{Sec.~\ref*{#1}}}
\newcommand{\Eq}[1]{\hyperref[#1]{Eq.~(\ref*{#1})}}

\begin{document}
\title{Fate of fermionic correlations for an accelerated observer: field-mode versus detector protocols}
\author{Omid Yahyayi Monem}
\author{Hosein Mohammadzadeh}\email{mohammadzadeh@uma.ac.ir}
\affiliation{Department of Physics, University of Mohaghegh Ardabili, P.O. Box 179, Ardabil, Iran}
\author{Hossein Mehri-Dehnavi}
\affiliation{Department of Artificial Intelligence and Quantitative Research, EigenFinTech Inc., 18 Bingham Street, Richmond Hill, ON L4C 9R1, Canada}

\begin{abstract}
For a Dirac field, the entanglement between an inertial observer and a uniformly accelerated one survives even at infinite acceleration, which is usually read as a direct consequence of the Unruh effect. We show that it is instead a property of how the accelerated observer is read out. The standard single-mode field description and a two-level Unruh--DeWitt detector are two members of one family of generalized amplitude-damping channels. For the field mode, the surviving correlations follow from Pauli blocking, which we derive from the complete two-sector Dirac structure and analyze for all three pairs of the tripartite state. A detector satisfying the KMS condition instead relaxes to a Fermi--Dirac population, and its entanglement with the inertial partner dies at a finite time for every finite acceleration. We obtain this death time in closed form, show that it is the same for all pure initial states, that Werner states die earlier, and that in real time it scales as the inverse acceleration within 12\%. The CHSH and steering violations are also lost at fixed times that do not depend on the acceleration, even for an inertial detector, so only the finite-time death of entanglement is caused by the Unruh temperature.
\end{abstract}
\maketitle

\section{Introduction}\label{sec:intro}
Relativistic quantum information has established that entanglement and other quantum correlations \cite{horodecki2009} depend on the state of motion of the observers who share them \cite{peres2004,crispino2008}. The underlying reason is the Unruh effect: the Minkowski vacuum is a thermal state with respect to the modes of a uniformly accelerated observer \cite{fulling1973,davies1975,unruh1976}. For bosonic modes, the entanglement with an accelerated partner vanishes only in the limit of infinite acceleration \cite{fuentes2005,adesso2007}. For a Dirac field in the single-mode approximation it instead tends to a finite value \cite{alsing2006}, and this residual entanglement can be used as a resource~\cite{farahmand2017}. Subsequent work studied the roles of the particle and antiparticle sectors \cite{martin2011,montero2011}, the choice of Unruh modes \cite{bruschi2010}, and discord and mutual information \cite{datta2009,mehri2011}. In parallel, two-level detectors on accelerated trajectories were used to study the generation of entanglement from the vacuum, entanglement dynamics and sudden death \cite{reznik2003,benatti2004,landulfo2009}. Particle creation by a time-dependent background affects quantum entanglement in a similar way in cosmology, for example in an expanding universe~\cite{farahmand2017b}.

Recent work has continued to study accelerated detectors and fields in several settings. For two uniformly accelerated Unruh--DeWitt detectors, the entropic uncertainty relation with quantum memory was found to depend on acceleration in a way that is controlled by the initial correlations and by the interplay between quantum discord and the missing information \cite{du2026}. In a thermal background field, the entanglement between accelerated detectors is degraded, but acceleration-induced transparency can protect it \cite{pan2026}. Entanglement, discord and the Bell nonlocality bound were studied for detector probes near a black hole \cite{lin2026}. The basis-independent coherence between two modes of a free Dirac field decreases with acceleration but remains finite in the limit of infinite acceleration \cite{du2025}. The geometric measure of quantum discord of two-qubit mixed states of Dirac fields was studied in a Schwarzschild background under phase damping, phase flip and bit flip channels, where the accessible discords decrease with the Hawking acceleration without sudden death, while the inaccessible discords grow from zero \cite{xiong2026}. For a quantum battery encoded in Dirac field modes of accelerated observers, the Unruh effect was found to enhance the battery capacity, and the combined effect of environmental noise and the Unruh effect was analyzed \cite{wang2026}.

The residual fermionic correlation is usually presented as a consequence of the Unruh effect. It is, however, obtained for a specific and idealized readout: a single Rindler mode, projected onto a qubit, with no time dependence. The detector studies mentioned above describe the same physical situation through a different readout, and they find sudden death of entanglement. The two descriptions have so far not been compared for the same initial state, with the same set of correlation measures, and within a common framework. Doing so is the aim of this paper, and it allows us to decide whether the survival of fermionic correlations is a property of the Unruh effect or of the protocol.

The paper is organized as follows. In \Sec{sec:field} we set up the benchmark, the standard field-mode protocol. We derive it from the complete two-sector Dirac structure, show that the asymmetry between the vacuum and the one-particle state is a Pauli-blocking effect, and quantify all correlations among Alice, the accessible mode and the inaccessible mode, including where the correlations lost by the accessible pair go. To see what a physical probe would register, \Sec{sec:det} describes a two-level Unruh--DeWitt detector, where the KMS condition fixes a Fermi--Dirac equilibrium population and the dynamics is a generalized amplitude-damping channel. \Sec{sec:resdet} gives closed-form results for a shared Bell pair, including the exact sudden-death time of entanglement and the behavior of mutual information, discord and classical correlation. In \Sec{sec:comp} both protocols are placed in one parameter plane and compared measure by measure, which shows why one protocol keeps its entanglement and the other loses it. To see which of these losses really need the Unruh temperature, the same section also tests Bell nonlocality and steering. \Sec{sec:init} tests how general this is by changing the initial state, and \Sec{sec:rates} translates the dimensionless results into real time with explicit detector rates, including the real times at which all the losses occur. \Sec{sec:disc} gives our conclusions, a discussion of their meaning and the limitations of the analysis.

The amplitude-damping channel, the generalized amplitude-damping (GAD) channel~\cite{nielsen2000,srikanth2008} and the sudden death of Bell-state entanglement~\cite{yu2004,yu2009,almeida2007} are known. To the best of our knowledge, the following results are new. We describe the field-mode and the detector protocols as two members of one two-parameter GAD family, and we derive the field-mode asymmetry as Pauli blocking from the complete two-sector Dirac structure. We give the full analysis of all three pairs of the field-mode tripartite state, with explicit monogamy saturation and vanishing three-tangle. We obtain the exact sudden-death time of the detector in closed form, the boundary of the entangled region for the whole GAD family, the universality of the death time for all pure states, and its shortening for Werner states. We show that the real-time death time scales as the inverse acceleration, and that the classical correlation read out from the detector is independent of the Unruh temperature. We also include Bell nonlocality and steering in the comparison (\Sec{sec:comp}). Their boundaries in the GAD family do not depend on the temperature, and this shows which loss of correlation is really caused by the Unruh effect and which one would happen also without acceleration. The CHSH threshold for amplitude damping \cite{miranowicz2004,zhang2020}, its independence of the equilibrium population \cite{rutkowski2025}, the loss of CHSH violation and steering for accelerated detectors in a perturbative model \cite{tian2013,liu2018}, and the CHSH result for the field mode \cite{friis2011,omkar2016} are known. New, as far as we found, are the steering line for the whole GAD family, the statement that the detector loses these violations also without acceleration, so that only entanglement death needs the Unruh temperature, and the single picture containing both protocols. Units are $\hbar=c=k_B=1$; $\log=\log_2$, and entropic quantities are in bits.

\section{Dirac field-mode protocol}\label{sec:field}
The aim of this section is to establish the benchmark against which the detector protocol is later compared. The statement that fermionic entanglement survives at infinite acceleration rests on a single-mode description of the accelerated qubit, in which the accessible mode is only part of a larger entangled field state. We first derive this description from the complete two-sector Dirac structure with explicit charge conservation, so that the origin of the asymmetry between the Minkowski vacuum and the one-particle state becomes transparent. We then compute all correlations of the resulting three-mode state of Alice, the accessible mode $R$ and the inaccessible mode $\bar R$. The pair $(A,R)$ is what the detector protocol will be compared with in \Sec{sec:comp}, and the pairs containing $\bar R$ show where the lost correlations go. The results are shown in \Fig{fig:fentang}, \Fig{fig:fmi} and \Fig{fig:fdisc}. Throughout this paper $S$ denotes the von Neumann entropy,
\begin{equation}
S(\rho)=-\Tr\,\rho\log\rho ,
\end{equation}
and $h(x)=-x\log x-(1-x)\log(1-x)$ is the binary entropy.

\subsection{Two-sector structure}
Let Alice be inertial and Rob uniformly accelerated with acceleration $a$. For a Minkowski frequency $\omega$ the Dirac field has particle ($a$) and antiparticle ($b$) operators. They are related to the Rindler operators $c^{\sigma},d^{\sigma}$ ($\sigma=\mathrm I,\mathrm{II}$ labels the two Rindler wedges) by \cite{alsing2006}
\begin{align}
a &= \cos r\, c^{\rm I}-\sin r\, d^{{\rm II}\dagger},\qquad  b=\cos r\, d^{\rm I}+\sin r\, c^{{\rm II}\dagger}.
\end{align}
The acceleration enters only through the parameter $r\in[0,\pi/4]$,
\begin{equation}
\cos r=\big(1+e^{-2\pi\omega/a}\big)^{-1/2},
\end{equation}
so that $r=0$ describes the inertial observer and $r=\pi/4$ the infinite-acceleration limit. The conserved charge is
\begin{equation}
Q=N_{c^{\rm I}}-N_{d^{\rm I}}+N_{c^{\rm II}}-N_{d^{\rm II}}.
\end{equation}
The operator $a$ lowers the charge by one unit, whereas $b$ raises it by one unit. The Minkowski vacuum is annihilated by $a$, $b$ and by their two companions,
\begin{equation}
\cos r\,d^{\rm II}+\sin r\,c^{{\rm I}\dagger},\qquad
\cos r\,c^{\rm II}-\sin r\,d^{{\rm I}\dagger}.
\end{equation}
It therefore factorizes into two pairs, up to ordering signs,
\begin{align}
\ket{0}_M=\;&\big(\cos r\ket{00}+\sin r\ket{11}\big)_{c^{\rm I}d^{\rm II}}\nonumber\otimes\big(\cos r\ket{00}+\sin r\ket{11}\big)_{d^{\rm I}c^{\rm II}} .
\end{align}
The one-particle state is $\ket{1}_M=a^\dagger\ket{0}_M$, with
\begin{equation}
a^\dagger=\cos r\,c^{{\rm I}\dagger}-\sin r\,d^{\rm II}.
\end{equation}
Because $(c^{\rm I\dagger})^2=0$, the two terms add coherently and
\begin{equation}
\ket{1}_M=\ket{1,0}_{c^{\rm I}d^{\rm II}}\otimes\big(\cos r\ket{00}+\sin r\ket{11}\big)_{d^{\rm I}c^{\rm II}} .
\label{eq:one}
\end{equation}
We verified \Eq{eq:one} and the canonical anticommutation relations numerically in an explicit four-mode Jordan--Wigner representation (mode order $c^{\rm I},d^{\rm II},d^{\rm I},c^{\rm II}$). The checks cover the norm of the states, the charges
\begin{equation}
Q\ket{0}_M=0,\qquad Q\ket{1}_M=+\ket{1}_M,
\end{equation}
and the occupation of the accessible mode, $\langle n_{c^{\rm I}}\rangle=\sin^2 r$ in the vacuum and $1$ in $\ket{1}_M$.

\Eq{eq:one} gives the physical content of the asymmetry. The antiparticle-sector pair $(d^{\rm I},c^{\rm II})$ is in the same pure thermal state in both $\ket{0}_M$ and $\ket{1}_M$ and carries no information about Alice's qubit. In the particle sector, thermal pair creation $\ket{00}\to\ket{11}$ of the vacuum is Pauli-blocked once $c^{\rm I}$ is occupied. This is the fermionic counterpart of the $(1+n)$ factor for bosons; with two occupation levels per mode it appears as saturation of the occupation to 1, not as a probability of return to the ground state.

\subsection{Tripartite state and reduced states}
Let Alice and Rob share $\ket{\Phi^+}=(\ket{0}_A\ket{0}_M+\ket{1}_A\ket{1}_M)/\sqrt2$. We write $R\equiv c^{\rm I}$ for the accessible mode and $\bar R\equiv d^{\rm II}$ for the inaccessible one, and abbreviate $c=\cos r$, $s=\sin r$. Dropping the factorized antiparticle pair, the state is
\begin{equation}
\ket{\psi}_{AR\bar R}=\tfrac1{\sqrt2}\big(c\ket{000}+s\ket{011}+\ket{110}\big).
\label{eq:psi}
\end{equation}
We place Alice's mode first in the Jordan--Wigner ordering; all reduced states and partial transposes below are computed in this representation, with subsystem order $(A,R,\bar R)$. A different mode ordering changes only the signs of the coherences $\rho_{00,11}$ and $\rho_{01,10}$. For the X states below this is the same as the local unitary $S\otimes S$ with $S=\mathrm{diag}(1,i)$, so none of the measures depends on the ordering.

In the bases $\{00,01,10,11\}$ of the respective pair the reduced states are
\begin{align}
\rho_{AR}&=\tfrac12\!\begin{pmatrix}c^2&0&0&c\\0&s^2&0&0\\0&0&0&0\\c&0&0&1\end{pmatrix}\!, \quad
\rho_{A\bar R}=\tfrac12\!\begin{pmatrix}c^2&0&0&0\\0&s^2&s&0\\0&s&1&0\\0&0&0&0\end{pmatrix}\!,\qquad
\rho_{R\bar R}=\tfrac12\!\begin{pmatrix}c^2&0&0&cs\\0&0&0&0\\0&0&1&0\\cs&0&0&s^2\end{pmatrix}\!. \label{eq:red}
\end{align}
We checked these against the partial traces of \Eq{eq:psi}. The state $\rho_{AR}$ is obtained from the Bell pair by an amplitude-damping channel acting on Rob's qubit,
\begin{align}
\rho_{AR}&=(\id\otimes\mathcal E_r)(\Phi^+),\qquad \nonumber
K_0=\mathrm{diag}(\cos r,1),\qquad K_1=\sin r\ket1\!\bra0,
\end{align}
where $K_0,K_1$ are the Kraus operators of $\mathcal E_r$. Its fixed point is $\ket1$, so it is a GAD channel with $p_{\rm eq}=1$ and $\epsilon=\cos^2r$ (\Sec{sec:gad}). All three states are X states, which makes every quantity below explicit. The marginals have the entropies
\begin{equation}
S(\rho_A)=1,\qquad S(\rho_R)=h\!\Big(\frac{c^2}{2}\Big),\qquad S(\rho_{\bar R})=h\!\Big(\frac{s^2}{2}\Big).
\end{equation}

\subsection{Entanglement}\label{sec:ent}
We quantify entanglement between two parties $X$ and $Y$ with the negativity and the logarithmic negativity. The partial transpose $\rho^{T_Y}$ of a separable state has no negative eigenvalue, so a negative eigenvalue witnesses entanglement \cite{peres1996}; for two qubits this is also sufficient. The negativity is the sum of the moduli of the negative eigenvalues of $\rho^{T_Y}$ \cite{vidal2002}, and the logarithmic negativity follows from the trace norm \cite{plenio2005},
\begin{align}
\mathcal N(\rho_{XY})&=\frac{\|\rho_{XY}^{T_Y}\|_1-1}{2},\qquad \nonumber
E_N=\log\|\rho_{XY}^{T_Y}\|_1=\log(1+2\mathcal N).
\end{align}
Both are defined for a bipartite state. The negativity measures how strongly the partial transpose fails to be positive. The logarithmic negativity is an entanglement monotone that is not convex \cite{plenio2005} and an upper bound on the distillable entanglement \cite{vidal2002}; it is expressed in bits. For the three pairs of our tripartite state we evaluate both on each reduced state in \Eq{eq:red}.

For an X state with diagonal $(a,b,c',d)$ and coherences $z=\rho_{00,11}$, $w=\rho_{01,10}$, the partial transpose swaps $z\leftrightarrow w$, and the negativity is the modulus of the negative eigenvalue of the $2\times2$ block that contains the larger coherence. For the three pairs this gives exactly
\begin{align}
\mathcal N_{AR}&=\tfrac12\cos^2r, \qquad \mathcal N_{A\bar R}=\tfrac12\sin^2r,\qquad \nonumber
\mathcal N_{R\bar R}=\tfrac14\Big(\sqrt{1+\sin^22r}-1\Big),
\label{eq:Nfield}
\end{align}
and, with $E_N=\log(1+2\mathcal N)$,
\begin{align}
E_{N,AR}&=\log(1+\cos^2r), \qquad E_{N,A\bar R}=\log(1+\sin^2r),\qquad \nonumber
E_{N,R\bar R}=\log\tfrac{1+\sqrt{1+\sin^22r}}{2}.
\end{align}
In the inertial limit, $\mathcal N_{AR}=1/2$ and $E_{N,AR}=1$, and the other two vanish. At $r=\pi/4$ (the infinite-acceleration limit) we have $\mathcal N_{AR}=\mathcal N_{A\bar R}=1/4$, corresponding to $E_N=0.585$, and $\mathcal N_{R\bar R}=(\sqrt2-1)/4=0.104$, corresponding to $E_N=0.272$.

\begin{figure}[t]\centering
\includegraphics[width=.9\textwidth]{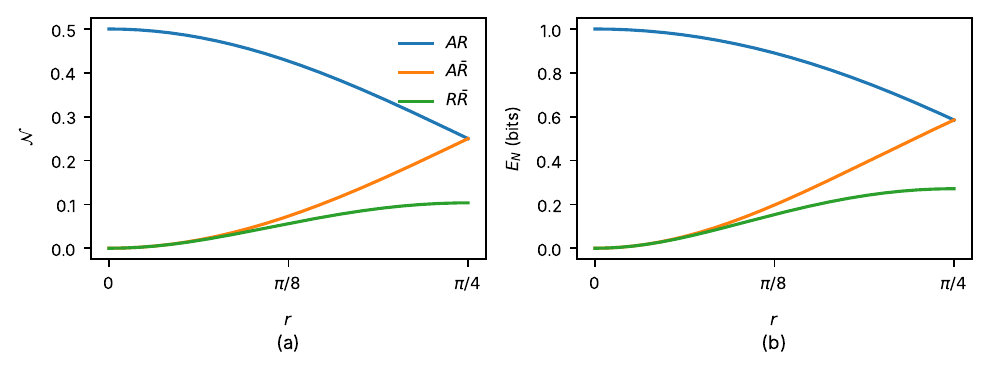}
\caption{Field-mode protocol: entanglement of the three pairs $AR$, $A\bar R$ and $R\bar R$ as a function of the acceleration parameter $r$ ($r=\pi/4$ is the infinite-acceleration limit). (a) Negativity $\mathcal N$ versus $r$. (b) Logarithmic negativity $E_N$ (in bits) versus $r$.}\label{fig:fentang}
\end{figure}

These results are plotted in \Fig{fig:fentang}. Panel (a) shows the negativity of the three pairs versus $r$. The accessible entanglement $\mathcal N_{AR}$ decreases from $1/2$ to $1/4$ but never reaches zero, the entanglement $\mathcal N_{A\bar R}$ with the inaccessible mode grows from zero to the same value $1/4$, and $\mathcal N_{R\bar R}$ rises to $0.104$. Panel (b) shows the same three curves for the logarithmic negativity, which has the same ordering. The accessible entanglement therefore does not vanish at infinite acceleration: half of it is moved to $A\bar R$ and a smaller part to $R\bar R$.

\subsection{Mutual information}
\begin{figure}[t]\centering
\includegraphics[width=.55\textwidth]{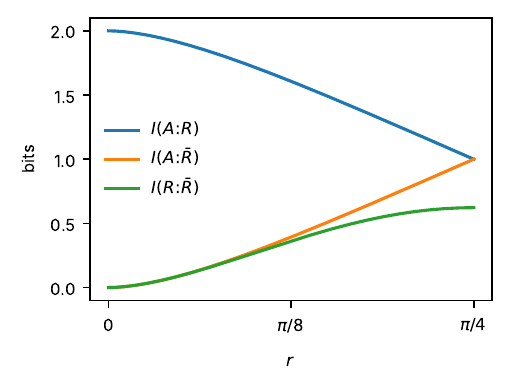}
\caption{Field-mode protocol: mutual information $I$ (in bits) of the pairs $AR$, $A\bar R$ and $R\bar R$ versus the acceleration parameter $r$ ($r=\pi/4$ is the infinite-acceleration limit).}\label{fig:fmi}
\end{figure}

The mutual information between two parties $X$ and $Y$,
\begin{equation}
I(X\!:\!Y)=S(\rho_X)+S(\rho_Y)-S(\rho_{XY}),
\end{equation}
is the total amount of correlation, classical and quantum, between them. It is nonnegative and vanishes only for product states. Because $\ket\psi$ is pure, $S(\rho_{AR})=S(\rho_{\bar R})$, $S(\rho_{A\bar R})=S(\rho_R)$ and $S(\rho_{R\bar R})=S(\rho_A)=1$, so
\begin{align}
I(A\!:\!R)&=1+h\!\big(\tfrac{\cos^2r}{2}\big)-h\!\big(\tfrac{\sin^2r}{2}\big),\nonumber\\
I(A\!:\!\bar R)&=1+h\!\big(\tfrac{\sin^2r}{2}\big)-h\!\big(\tfrac{\cos^2r}{2}\big),\nonumber\\
I(R\!:\!\bar R)&=h\!\big(\tfrac{\cos^2r}{2}\big)+h\!\big(\tfrac{\sin^2r}{2}\big)-1. \label{eq:Ifield}
\end{align}
Hence $I(A\!:\!R)+I(A\!:\!\bar R)=2S(\rho_A)=2$ for all $r$; this is a general consequence of purity, not a property of the channel. At $r=\pi/4$ (the infinite-acceleration limit), $I(A\!:\!R)=I(A\!:\!\bar R)=1$ and $I(R\!:\!\bar R)=0.623$. \Fig{fig:fmi} shows that $I(A\!:\!R)$ falls from the Bell-pair value of 2 bits to 1 bit, that $I(A\!:\!\bar R)$ is its mirror image rising from 0 to 1 bit, so that their sum stays at 2 bits, and that $I(R\!:\!\bar R)$ rises from 0 to $0.623$ bits.

\subsection{Quantum discord}\label{sec:fdisc}
Part of the mutual information can be obtained by local measurements, and the rest cannot. For a measurement on the second party $Y$ with projectors $\{\Pi_k\}$ that occur with probabilities $p_k$ and leave $X$ in the states $\rho_X^{(k)}$, the classical correlation is the maximal information gained on $X$ \cite{henderson2001},
\begin{equation}
J(X\!:\!Y)=\max_{\{\Pi_k\}}\Big[S(\rho_X)-\sum_k p_k\,S\big(\rho_X^{(k)}\big)\Big],
\end{equation}
and the quantum discord is the remainder \cite{ollivier2001},
\begin{equation}
D(X\!:\!Y)=I(X\!:\!Y)-J(X\!:\!Y).
\end{equation}
Both are defined for two parties and are not symmetric under exchange of $X$ and $Y$. The discord captures quantum correlations beyond entanglement: it can be nonzero for separable states, and it vanishes only for states that are classical on the measured party (for a review see Ref.~\cite{modi2012}). For X states the optimal measurement is either along $\sigma_z$ or in the $xy$ plane \cite{ali2010}. Since this recipe is not exact for every X state~\cite{chen2011}, we checked every result below by brute-force minimization over projective measurements. Evaluating the recipe for the six cases gives, with
\begin{equation}
\kappa=\sqrt{1-\tfrac14\sin^22r},
\end{equation}
the discords
\begin{align}
D(A\!:\!R)&=h(\tfrac{c^2}{2})-h(\tfrac{s^2}{2})+h(\tfrac{1+c}{2}),\nonumber\\
D(R\!:\!A)&=1-h(\tfrac{s^2}{2})+h(\tfrac{1+\kappa}{2}),\nonumber\\
D(A\!:\!\bar R)&=h(\tfrac{s^2}{2})-h(\tfrac{c^2}{2})+h(\tfrac{1+s}{2}),\nonumber\\
D(\bar R\!:\!A)&=1-h(\tfrac{c^2}{2})+h(\tfrac{1+\kappa}{2}),\nonumber\\
D(R\!:\!\bar R)&=h(\tfrac{s^2}{2})-1+h(\tfrac{1+s}{2}),\nonumber\\
D(\bar R\!:\!R)&=h(\tfrac{c^2}{2})-1+h(\tfrac{1+c}{2}).
\label{eq:Dfield}
\end{align}
We compared all six expressions with a brute-force minimization over projective measurements at $r=0.15,0.4,0.7,\pi/4$; they agree to better than $10^{-14}$. They coincide with those of Ref.~\cite{mehri2011}. The two directions differ for every pair, $D(X\!:\!Y)\neq D(Y\!:\!X)$, and all six are nonzero for $r>0$. At $r=\pi/4$ (the infinite-acceleration limit), $D(A\!:\!R)=D(A\!:\!\bar R)=0.601$, $D(R\!:\!A)=D(\bar R\!:\!A)=0.543$ and $D(R\!:\!\bar R)=D(\bar R\!:\!R)=0.412$.

\begin{figure}[t]\centering
\includegraphics[width=1.0\textwidth]{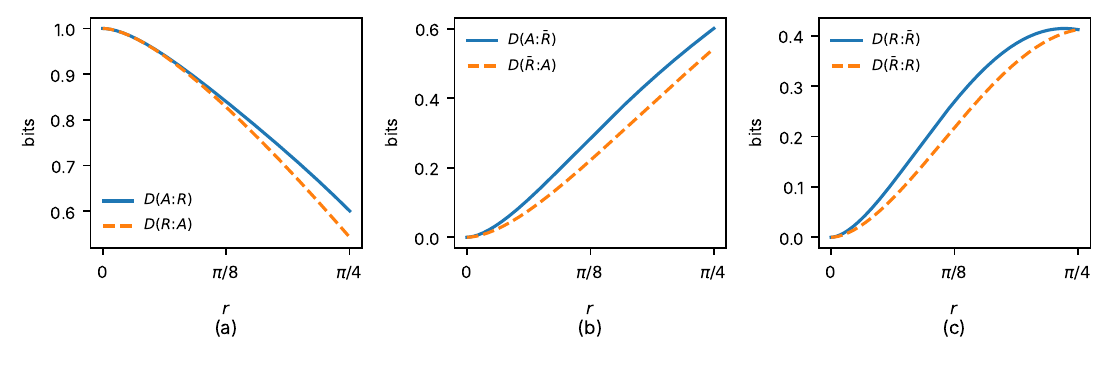}
\caption{Field-mode protocol: the six quantum discords (in bits) versus the acceleration parameter $r$ ($r=\pi/4$ is the infinite-acceleration limit). $D(X\!:\!Y)$ denotes the discord with the measurement performed on the second party $Y$; solid lines show $D(X\!:\!Y)$ and dashed lines the reversed direction. (a) The accessible pair $AR$: $D(A\!:\!R)$ and $D(R\!:\!A)$. (b) The pair $A\bar R$ formed by Alice and the inaccessible mode: $D(A\!:\!\bar R)$ and $D(\bar R\!:\!A)$. (c) The pair $R\bar R$ of the two modes of Rob: $D(R\!:\!\bar R)$ and $D(\bar R\!:\!R)$.}\label{fig:fdisc}
\end{figure}

\Fig{fig:fdisc} shows the six discords in three panels, one per pair. In panel (a), the discords $D(A\!:\!R)$ and $D(R\!:\!A)$ of the accessible pair fall from the Bell-pair value of 1 bit to $0.601$ and $0.543$ bits. In panel (b), the discords $D(A\!:\!\bar R)$ and $D(\bar R\!:\!A)$ of the pair with the inaccessible mode grow from zero to the same two values. In panel (c), $D(R\!:\!\bar R)$ and $D(\bar R\!:\!R)$ grow from zero to $0.412$ bits, with $D(R\!:\!\bar R)$ passing a very shallow maximum of $0.414$ bits at $r\approx0.74$, just below $\pi/4$.

\paragraph*{Parity.} The Bell pair has even total fermion parity and is allowed. Local $\sigma_x$-type measurements on a single fermionic mode violate parity superselection \cite{banuls2007}, so the field-mode discords above are the usual qubit-encoded values and must be read with that restriction. If only the parity-allowed $\sigma_z$ measurements are used, the minimization is restricted and the resulting discord is an upper bound to \Eq{eq:Dfield}. At $r=\pi/4$ it equals $0.689$ for $(A,R)$ and $(A,\bar R)$ and $0.500$ for $(R,\bar R)$, in both directions.

\subsection{Monogamy}\label{sec:mono}
The monogamy of entanglement among the three modes can be tested with the concurrence \cite{wootters1998}. For $\ket\psi$ we find
\begin{equation}
C_{AR}=\cos r,\qquad C_{A\bar R}=\sin r ,
\end{equation}
and hence
\begin{equation}
C_{AR}^2+C_{A\bar R}^2=1=C^2_{A|R\bar R},\qquad \tau_{AR\bar R}=0,
\end{equation}
where the last equality was checked with the Cayley hyperdeterminant. The Coffman--Kundu--Wootters inequality \cite{ckw2000} is therefore saturated: what $A$ and $R$ lose, $A$ and $\bar R$ gain, with no genuine tripartite component. At $r=\pi/4$ (the infinite-acceleration limit), $C_{AR}=C_{A\bar R}=1/\sqrt2$.

\section{Detector protocol}\label{sec:det}
The field-mode channel of \Sec{sec:field} is an idealized, time-independent projection onto one Rindler mode. A physical accelerated observer would instead carry a probe that interacts with the field and thermalizes with it. The aim of this section is to describe such a probe, a two-level Unruh--DeWitt detector, and to show that its dynamics is fixed by the KMS condition up to a single rate. This puts it in the same GAD family as the field mode, but at a different point of that family.

\subsection{KMS and detailed balance}
Take Alice's qubit inert and Rob's qubit a two-level detector with gap $\Omega$ and free Hamiltonian
\begin{equation}
H_D=\frac{\Omega}{2}\sigma_z .
\end{equation}
The detector couples with strength $\lambda$ to a scalar observable $\mathcal O(\tau)$ of the field along its worldline,
\begin{equation}
H_{\rm int}=\lambda\,\sigma_x\otimes\mathcal O(\tau).
\end{equation}
For a Dirac field one can take, for example, $\mathcal O=\bar\psi\psi$, a bosonic bilinear, so the detector Hilbert space is an ordinary qubit and no parity superselection arises. In the Minkowski vacuum the Wightman function of $\mathcal O$ along the accelerated trajectory satisfies the KMS condition \cite{kubo1957} at inverse temperature $2\pi/a$ \cite{crispino2008}. This follows from the Bisognano--Wichmann property and does not depend on the field statistics. In the weak-coupling, Born--Markov and secular limit the detector obeys a master equation of Lindblad form \cite{gks1976,lindblad1976},
\begin{equation}
\dot\rho=\gamma_\downarrow\mathcal D[\sigma_-]\rho+\gamma_\uparrow\mathcal D[\sigma_+]\rho-i[\Omega'\sigma_z/2,\rho],
\label{eq:lind}
\end{equation}
where the KMS condition fixes the ratio of the excitation and de-excitation rates,
\begin{equation}
\frac{\gamma_\uparrow}{\gamma_\downarrow}=e^{-2\pi\Omega/a}.
\end{equation}
With $\gamma=\gamma_\uparrow+\gamma_\downarrow$ the total rate, a model-dependent function of $\Omega$, $a$ and $\lambda$, the equilibrium excited-state population is
\begin{equation}
p\equiv\frac{\gamma_\uparrow}{\gamma}=\frac{1}{e^{2\pi\Omega/a}+1}.
\label{eq:p}
\end{equation}
Field statistics enters only through $\gamma$. For $\Omega=\omega$ this number equals $\sin^2r$, because the Fermi--Dirac occupation of one fermionic mode is the Gibbs population of a two-level system. This is the right reading of $\sin^2r$: an equilibrium population, not an excitation probability of a channel.

\subsection{The thermal (GAD) channel}\label{sec:gad}
Solving \Eq{eq:lind} gives the GAD channel $\mathcal E_{\epsilon,p}$ with $\epsilon=e^{-\gamma t}$. Its four Kraus operators are ($\ket 0$ ground state, $\ket1$ excited state)
\begin{align}
K_0&=\sqrt{1-p}\,\mathrm{diag}(1,\sqrt\epsilon), \qquad  K_1=\sqrt{(1-p)(1-\epsilon)}\,\ket0\!\bra1,\nonumber\\
K_2&=\sqrt{p}\,\mathrm{diag}(\sqrt\epsilon,1), \qquad K_3=\sqrt{p(1-\epsilon)}\,\ket1\!\bra0,\nonumber
\end{align}
up to a local unitary that does not affect any measure. Populations relax to the Gibbs state and coherences decay as $\sqrt\epsilon$,
\begin{equation}
\rho_{11}(t)=p+\big(\rho_{11}(0)-p\big)\epsilon .
\end{equation}
We checked that integrating \Eq{eq:lind} reproduces these Kraus operators to machine precision. The channel is non-unital for $p\neq1/2$ and its unique fixed point is the Gibbs state, so it thermalizes every initial state. Applied to Rob's qubit of $\Phi^+$ (basis $00,01,10,11$), with $u=p(1-\epsilon)$ and $v=(1-p)(1-\epsilon)$, it gives
\begin{equation}
\rho_{AR}=\frac12\begin{pmatrix}1-u&0&0&\sqrt\epsilon\\0&u&0&0\\0&0&v&0\\\sqrt\epsilon&0&0&1-v\end{pmatrix}.
\label{eq:rhodet}
\end{equation}
For $p\to1$ and $\epsilon=\cos^2r$ it reduces to $\rho_{AR}$ of the field-mode protocol, \Eq{eq:red}. Alice's marginal stays $\id/2$, and Rob's marginal is
\begin{equation}
\rho_R=\mathrm{diag}(1-\beta,\beta),\qquad \beta=\tfrac12\big[\epsilon+2p(1-\epsilon)\big].
\end{equation}

\section{Detector protocol: results for a Bell pair}\label{sec:resdet}
In this section we evaluate the correlation measures of \Sec{sec:field} for the detector--Alice pair $(A,R)$, starting from the Bell pair. The aim is to obtain closed-form expressions that show when and how each kind of correlation is lost, and in particular the exact time at which the entanglement dies. We use the abbreviation $\theta=\pi\Omega/a$, so that
\begin{equation}
1-2p=\tanh\theta .
\end{equation}

\subsection{Entanglement}
\begin{figure}[t]\centering
\includegraphics[width=.95\textwidth]{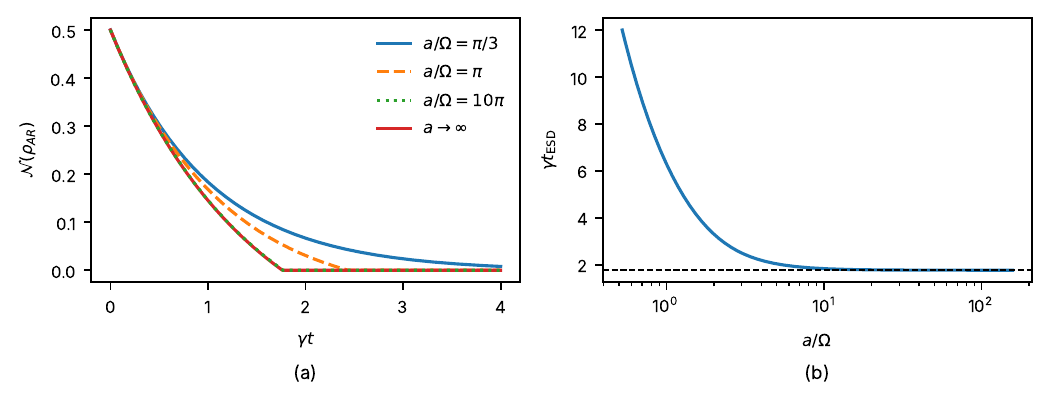}
\caption{Detector protocol: entanglement sudden death for the pair $(A,R)$. (a) Negativity $\mathcal N(\rho_{AR})$ versus $\gamma t$ for $a/\Omega=\pi/3$, $\pi$, $10\pi$ and $a\to\infty$. (b) Sudden-death time $\gamma t_{\rm ESD}$, \Eq{eq:esd}, versus $a/\Omega$ (logarithmic axis); the dashed line is the $a\to\infty$ value $1.763$.}\label{fig:esd}
\end{figure}

The concurrence and the negativity of \Eq{eq:rhodet} are
\begin{align}
C&=\max\!\Big[0,\ \sqrt\epsilon-\frac{1-\epsilon}{2\cosh\theta}\Big],\label{eq:C}\\
\mathcal N&=\max\!\Big[0,\ \tfrac14\Big(\sqrt{\tanh^2\!\theta\,(1-\epsilon)^2+4\epsilon}-(1-\epsilon)\Big)\Big],\label{eq:N}
\end{align}
and $E_N=\log(1+2\mathcal N)$. We verified them against numerical partial transposition and Wootters' concurrence~\cite{wootters1998}. Entanglement vanishes when $\sqrt\epsilon\le(1-\epsilon)/(2\cosh\theta)$, that is, at
\begin{align}
\sqrt{\epsilon^*}=\sqrt{1+\cosh^2\theta}-\cosh\theta,\qquad
\gamma t_{\rm ESD}&=2\ln\frac{1}{\sqrt{1+\cosh^2\theta}-\cosh\theta}.
\label{eq:esd}
\end{align}
For infinite acceleration ($\theta\to0$) the death time is $\gamma t_{\rm ESD}=2\ln(1+\sqrt2)=1.763$, and for small acceleration ($a\ll\Omega$) it approaches
\begin{equation}
\gamma t_{\rm ESD}\simeq2\ln(2\cosh\theta)\to\frac{2\pi\Omega}{a}.
\end{equation}
\Fig{fig:esd} illustrates this. In panel (a) the negativity of the detector--Alice pair starts at the Bell-pair value $1/2$ and reaches zero at a finite time for every finite acceleration. For $a/\Omega=\pi$ the death occurs at $\gamma t=2.44$, for $a/\Omega=10\pi$ it is already close to the $a\to\infty$ value of $1.76$, and for $a/\Omega=\pi/3$ it is delayed to $\gamma t=6.01$, beyond the plotted range, where the curve is still positive but very small. Panel (b) shows the death time itself: it grows without bound as $a\to0$ and approaches the dashed $a\to\infty$ line from above. For every finite $a$ the entanglement therefore dies in finite time, whereas in the field-mode channel $C=\cos r\ge1/\sqrt2$ for all $r\le\pi/4$.

\subsection{Mutual information}
With $S(\rho_A)=1$, $S(\rho_R)=h(\beta)$ and the spectrum of \Eq{eq:rhodet},
\begin{align}
\mu_\pm=\tfrac14\big[1+\epsilon\pm\sqrt{(1-\epsilon)^2\tanh^2\theta+4\epsilon}\big],\qquad \nonumber
\mu_3=\tfrac12p(1-\epsilon),\qquad \mu_4=\tfrac12(1-p)(1-\epsilon),
\end{align}
the mutual information is
\begin{equation}
I(A\!:\!R)=1+h(\beta)+\sum_i\mu_i\log\mu_i,
\end{equation}
where the sum runs over these four eigenvalues. It decreases monotonically from 2 to 0 as $\gamma t\to\infty$ (\Fig{fig:det}(c)).

\subsection{Quantum discord and classical correlation}
The state $\rho_{AR}$ is an X state with Bloch parameters $a_z=0$, $b_z=(1-\epsilon)\tanh\theta$, $c_1=-c_2=\sqrt\epsilon$ and $c_3=\epsilon$. Using the X-state recipe \cite{ali2010}, the classical correlation for a measurement on Rob is
\begin{align}
J_R=1-\min\{S^R_z,S^R_{xy}\},\qquad \nonumber
S^R_{xy}&=h\!\Big(\tfrac{1+\sqrt\epsilon}{2}\Big),\qquad  \nonumber
S^R_z=\sum_{\sigma=\pm}\tfrac{1+\sigma b_z}{2}\,h\!\Big(\tfrac12+\tfrac{\epsilon}{2(1+\sigma b_z)}\Big),
\end{align}
and for a measurement on Alice
\begin{align}
J_A=h(\beta)-\min\{S^A_z,S^A_{xy}\},\qquad  \nonumber
S^A_{xy}=h\!\Big(\tfrac{1+\sqrt{b_z^2+\epsilon}}{2}\Big),\qquad \nonumber
S^A_z =\tfrac12\sum_{\sigma=\pm}h\!\Big(\tfrac{1+|b_z+\sigma\epsilon|}{2}\Big).
\end{align}
The discords are $D_R=I-J_R$ and $D_A=I-J_A$. These expressions agree with exact numerical minimization over all projective measurements to $2\times10^{-15}$ for 20 parameter pairs $(\theta,\epsilon)$ in both directions. In general $D_R\neq D_A$; for example, for $\theta=2$ and $\epsilon=0.3$ one finds $D_R=0.402$ and $D_A=0.339$. For the measurement on Rob the $xy$ measurement is optimal on a fine grid covering all $(p,\epsilon)$, so
\begin{equation}
J_R=1-h\Big(\frac{1+\sqrt\epsilon}{2}\Big)
\end{equation}
depends only on $\gamma t$ and not on the Unruh temperature; the acceleration enters $D_R$ only through the mutual information. Discord and mutual information both tend to zero for $\gamma t\to\infty$, because the state tends to $\id/2\otimes\rho_{\rm Gibbs}$. In all the samples we scanned the discord was positive at every finite time, in particular after the entanglement has died.

\begin{figure}[t]\centering
\includegraphics[width=1.0\textwidth]{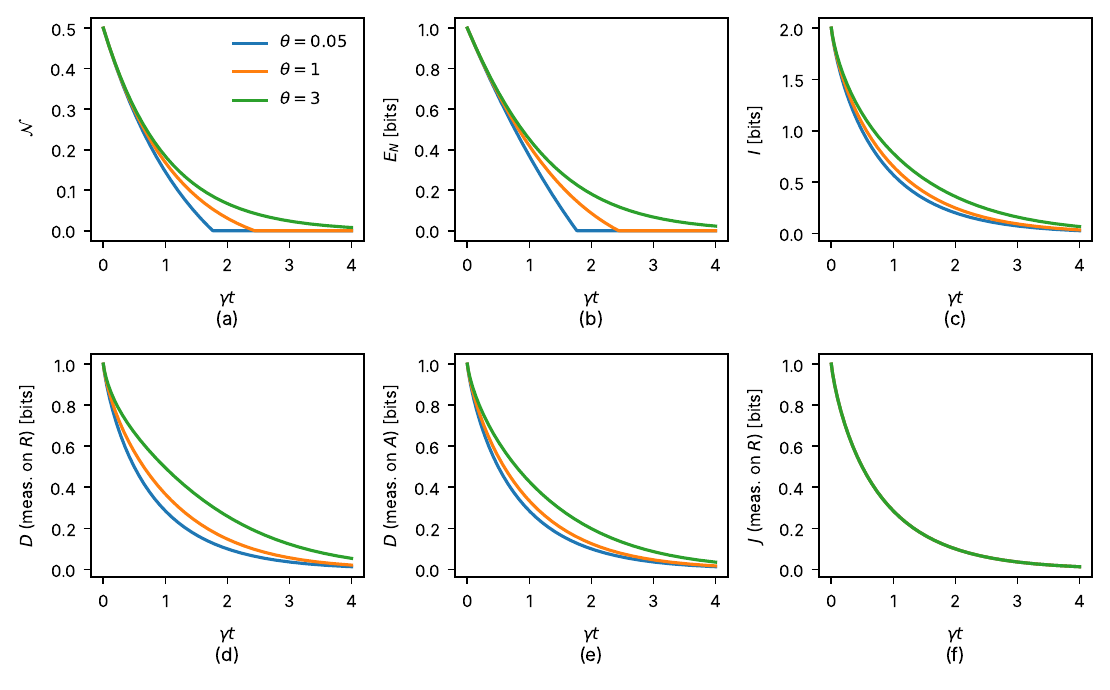}
\caption{Detector protocol: all correlation measures of the pair $(A,R)$ versus $\gamma t$ for $\theta=0.05$, $1$ and $3$. (a) Negativity $\mathcal N$. (b) Logarithmic negativity $E_N$ (bits). (c) Mutual information $I$ (bits). (d) Discord $D_R$ with the measurement on Rob (bits). (e) Discord $D_A$ with the measurement on Alice (bits). (f) Classical correlation $J_R$ with the measurement on Rob (bits); the three curves coincide because $J_R$ does not depend on $\theta$.}\label{fig:det}
\end{figure}

All measures are collected in \Fig{fig:det}. Panels (a) and (b) show the negativity and the logarithmic negativity, which vanish at the finite times of \Eq{eq:esd}: $\gamma t=1.76$ for $\theta=0.05$ and $2.44$ for $\theta=1$, while for $\theta=3$ the death occurs only at $6.01$, beyond the plotted range. Panels (c)--(f) show the mutual information, the two discords and the classical correlation, which stay positive throughout. At $\gamma t=2$ and $\theta=0.05$, for example, the entanglement is already gone while $I=0.200$ and $D_R=0.100$. The curves are ordered by $\theta$, so a smaller acceleration keeps all correlations for longer. In panel (f) the three curves coincide, which displays the temperature independence of $J_R$.

\section{Comparison of the two protocols}\label{sec:comp}
The previous sections describe two readouts of the same Bell pair, one that keeps entanglement and one that loses it. The aim of this section is to show that these outcomes are not unrelated: both protocols are GAD channels, and their different fates follow from where each sits in the space of channels. We then compare all correlation measures of the pair $(A,R)$ directly.

\begin{figure}[t]\centering
\includegraphics[width=.55\textwidth]{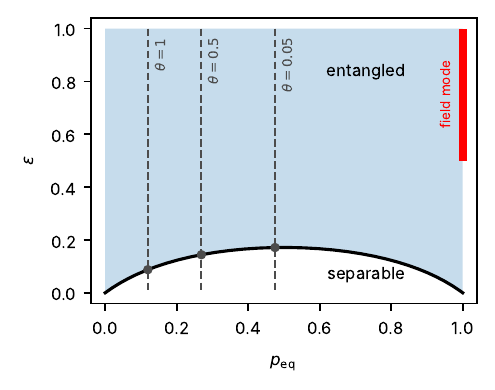}
\caption{Entangled region of $\mathcal E_{\epsilon,p_{\rm eq}}(\Phi^+)$ in the plane of the equilibrium population $p_{\rm eq}$ (horizontal axis) and the damping parameter $\epsilon$ (vertical axis). Thick red segment: field-mode channel. Dashed lines: detector channels $p_{\rm eq}=p$ for $\theta=1,0.5,0.05$; each moves down as $\epsilon$ decreases from 1 to 0 and leaves the entangled region at $\epsilon^*$ of \Eq{eq:boundary} (dots on the solid boundary).}\label{fig:phase}
\end{figure}

\Fig{fig:phase} places both protocols in one $(p_{\rm eq},\epsilon)$ plane. The field-mode channel is the segment $p_{\rm eq}=1$ with $\epsilon=\cos^2r\in[1/2,1]$. The detector channel is the vertical line $p_{\rm eq}=p\le1/2$, along which $\epsilon$ decreases in time from 1 to 0.

The boundary of the entangled region has a simple closed form that applies to the whole family. For $\mathcal E_{\epsilon,p_{\rm eq}}(\Phi^+)$ the concurrence is
\begin{equation}
C=\max\Big[0,\ \sqrt\epsilon-(1-\epsilon)\sqrt{p_{\rm eq}(1-p_{\rm eq})}\Big],
\end{equation}
so entanglement is lost at
\begin{equation}
\sqrt{\epsilon^*}=\frac{\sqrt{1+4p_{\rm eq}(1-p_{\rm eq})}-1}{2\sqrt{p_{\rm eq}(1-p_{\rm eq})}},
\label{eq:boundary}
\end{equation}
which reduces to \Eq{eq:esd} for $p_{\rm eq}=p$. The threshold is symmetric under $p_{\rm eq}\to1-p_{\rm eq}$ and is largest at $p_{\rm eq}=1/2$, where $\epsilon^*=(\sqrt2-1)^2$. It vanishes only at $p_{\rm eq}=0$ and $p_{\rm eq}=1$. For $p_{\rm eq}=0$ the channel is zero-temperature amplitude damping of one qubit, and $C=\sqrt\epsilon$ vanishes only asymptotically. The field-mode channel lies on the other protected line, $p_{\rm eq}=1$, so its entanglement cannot vanish for any $\epsilon>0$. The KMS condition instead gives $0<p_{\rm eq}=p<1/2$ for every finite acceleration $a>0$, and hence $\epsilon^*>0$. The persistence of the field-mode entanglement and the sudden death of the detector entanglement therefore follow from the positions of the two protocols in the same family.

\Fig{fig:phase} shows this geometry. The shaded region above the black curve is entangled, and the region below it is separable. The thick red segment on the right edge is the field-mode channel: it stays on the line $p_{\rm eq}=1$, where the boundary is at $\epsilon^*=0$, and so never leaves the entangled region. The dashed vertical lines are detector channels for $\theta=1$, $0.5$ and $0.05$; each runs downward as $\epsilon$ decreases in time and leaves the entangled region at the dot where it meets the boundary, which is the sudden-death point of \Eq{eq:esd}.

\begin{figure}[t]\centering
\includegraphics[width=1.0\textwidth]{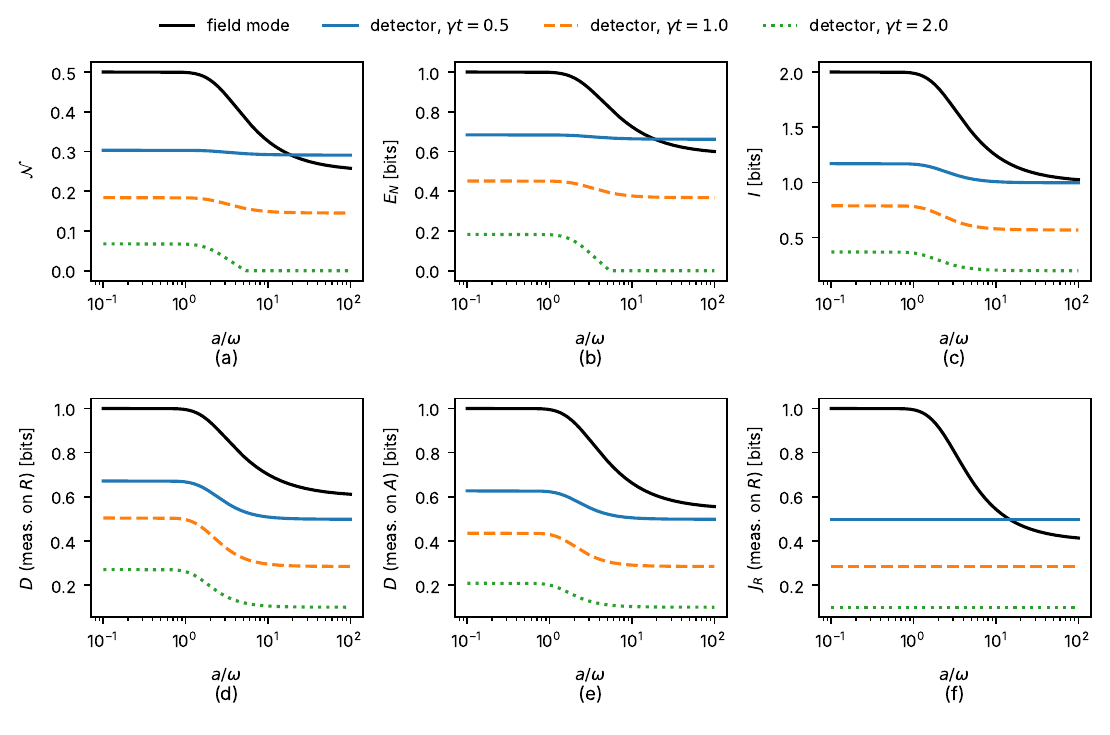}
\caption{Pair $(A,R)$: field mode (black) versus detector at $\gamma t=0.5,1,2$, plotted against $a/\omega$ (logarithmic axis, $\Omega=\omega$). The rate $\gamma$ depends on the coupling and on $a$ (\Sec{sec:rates}). (a) Negativity $\mathcal N$. (b) Logarithmic negativity $E_N$ (bits). (c) Mutual information $I$ (bits). (d) Discord $D_R$ with the measurement on Rob (bits). (e) Discord $D_A$ with the measurement on Alice (bits). (f) Classical correlation $J_R$ with the measurement on Rob (bits). The legend at the top applies to all panels.}\label{fig:cmp}
\end{figure}

\Fig{fig:cmp} compares all measures of the pair $(A,R)$ at equal $a/\omega$ (with $\Omega=\omega$). The field-mode values are time independent. They have the finite floors $\mathcal N=1/4$, $E_N=0.585$, $I=1$, $D_R=0.601$ and $D_A=0.543$ at $a\to\infty$. Panels (a)--(c) show that the field-mode negativity, logarithmic negativity and mutual information (black) decrease from their inertial values to these floors over roughly $a/\omega\sim1$--$20$, whereas the detector curves are almost flat in $a/\omega$ and lie lower the larger $\gamma t$ is. Panels (d) and (e) show the same for the two discords. In panel (f) the detector $J_R$ is exactly flat, as it does not depend on $a$, while the field-mode $J_R$ falls from 1 to $0.40$ at $a\to\infty$. For $\gamma t=2$ the detector negativity and logarithmic negativity in panels (a) and (b) vanish for $a/\omega\gtrsim5.4$.

For $\gamma t\ge1$ the detector lies below the field mode in every measure and at every $a/\omega$, and the gap grows with $\gamma t$. At shorter times and large accelerations this no longer holds. At $\gamma t=0.5$ the detector negativity and logarithmic negativity exceed the field-mode values for $a/\omega\gtrsim19$ (as $a\to\infty$ they tend to $\mathcal N=0.291$ and $E_N=0.662$, compared with $1/4$ and $0.585$), and the classical correlation is also larger for $a/\omega\gtrsim15$ (measurement on Rob) and $a/\omega\gtrsim30$ (measurement on Alice), while the mutual information and both discords stay below. More precisely, the detector lies below the field mode in every measure and at every $a/\omega$ only for $\gamma t>\ln2\simeq0.69$. In the detector protocol the quantity that survives longest is not entanglement but discord and classical correlation; in the field-mode protocol none of the measures vanishes at any finite acceleration.

\paragraph*{Bell nonlocality and steering.} Entanglement is not the strongest type of quantum correlation, because an entangled state may still have a local hidden-variable model \cite{werner1989}. To see which losses of correlation are caused by the Unruh temperature, we therefore also ask when the pair $(A,R)$ violates the CHSH inequality \cite{chsh1969} and when Alice can steer Rob's qubit \cite{wiseman2007}. For $\mathcal E_{\epsilon,p_{\rm eq}}(\Phi^+)$ the correlation matrix $T_{ij}=\Tr[\rho\,\sigma_i\otimes\sigma_j]$ is
\begin{equation}
T=\mathrm{diag}\big(\sqrt\epsilon,\,-\sqrt\epsilon,\,\epsilon\big).
\label{eq:T}
\end{equation}
Here we use the Kraus operators of \Sec{sec:gad}; the local unitary mentioned there rotates Rob's axes, $T\to TO^{\rm T}$ with a rotation $O$, and this does not change the eigenvalues of $T^{\rm T}T$ used below. The matrix $T$ does not depend on $p_{\rm eq}$: the coherences decay as $\sqrt\epsilon$ for every $p_{\rm eq}$, and $p_{\rm eq}$ drops out of $T_{zz}$ because Alice's marginal is $\id/2$. By the Horodecki criterion \cite{horodecki1995} the largest CHSH value is $B=2\sqrt{M}$, where $M$ is the sum of the two largest eigenvalues of $T^{\rm T}T$. Here $M=2\epsilon$, so
\begin{equation}
B_{\max}=2\sqrt{2\epsilon},
\label{eq:bell}
\end{equation}
and the CHSH inequality is violated only for $\epsilon>1/2$. That this condition does not depend on $p_{\rm eq}$ was also noted in Ref.~\cite{rutkowski2025}, and for $p_{\rm eq}=0$ it is the known result for amplitude damping \cite{miranowicz2004,zhang2020}. For the three-setting steering inequality of Cavalcanti et al.~\cite{cjwr2009} (CJWR) the largest value is $\sqrt{\Tr T^{\rm T}T}$ \cite{costa2016}. It is violated only for $\epsilon^2+2\epsilon>1$, that is, for $\epsilon>\sqrt2-1$.

Both boundaries are horizontal lines in the $(p_{\rm eq},\epsilon)$ plane, shown in \Fig[(a)]{fig:hier} together with the entanglement boundary of \Eq{eq:boundary}. Both lie above the entanglement boundary, because
\begin{equation}
\epsilon^*\le(\sqrt2-1)^2<\sqrt2-1<\tfrac12 .
\end{equation}
In the figure the regions are nested: the CHSH region is contained in the steering region, which is contained in the entangled region. For the detector the two thresholds correspond to the times
\begin{align}
\gamma t_{\rm Bell}=\ln2=0.693,\qquad
\gamma t_{\rm steer}=\ln(1+\sqrt2)=0.881,
\label{eq:tbell}
\end{align}
for every acceleration ($\gamma$ itself depends on $a$, see \Sec{sec:rates}). Loss of the CHSH violation and of steering for accelerated detectors was found before in a perturbative model \cite{tian2013,liu2018}. Our point is a different one: in the Markovian model these losses happen at fixed $\gamma t$ and do not need the Unruh temperature (\Sec{sec:rates}). The steering time is exactly half of the death time $2\ln(1+\sqrt2)$ of entanglement at $a\to\infty$, \Eq{eq:esd}. The order of the losses is therefore the same for all accelerations: first the CHSH violation, then the CJWR violation, then entanglement, while the discord stays positive in all cases we scanned (\Sec{sec:resdet}).

The value $\gamma t=\ln2$ also appeared in the comparison above, and for a simple reason. The last measure to fall below the field-mode value is $J_R$, which depends only on $\epsilon$ for both protocols. For the detector, $J_R=1-h[(1+\sqrt\epsilon)/2]$ (\Sec{sec:resdet}), and for the field mode \Eq{eq:Ifield} and \Eq{eq:Dfield} give
\begin{equation}
J_R=I(A\!:\!R)-D(A\!:\!R)=1-h\Big[\frac{1+\cos r}{2}\Big],
\end{equation}
the same function of $\epsilon=\cos^2r$. The field-mode pair at $a\to\infty$ has $\epsilon=\cos^2(\pi/4)=1/2$, so the two values of $J_R$ meet exactly at $\gamma t=\ln2$.

The field-mode segment $\epsilon=\cos^2r\in[1/2,1]$ lies above the CHSH line and touches it only at $r=\pi/4$ (the infinite-acceleration limit), as the red segment in \Fig[(a)]{fig:hier} shows. So the field-mode pair violates the CHSH inequality, with $B_{\max}=2\sqrt2\cos r$, at every finite acceleration, and its residual entanglement at $a\to\infty$ sits exactly on the bound $B=2$. This agrees with Ref.~\cite{friis2011}, where it was shown that the residual entanglement of accelerated fermions is not nonlocal, and with Ref.~\cite{omkar2016}, where the single-mode Dirac channel was treated as an amplitude-damping channel. Here the same result follows from the position of the field-mode segment in the GAD family. As for the discord, these statements use $\sigma_x$-type measurements on a fermionic mode, so they must be read with the parity restriction of \Sec{sec:fdisc}. For the detector there is no such restriction.

\section{Other initial states}\label{sec:init}
\begin{figure}[t]\centering
\includegraphics[width=.95\textwidth]{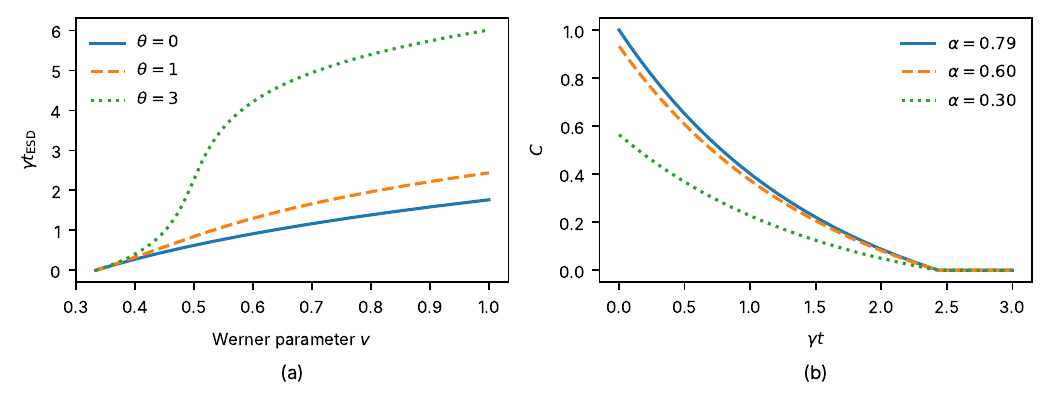}
\caption{Detector protocol with other initial states. (a) Sudden-death time $\gamma t_{\rm ESD}$ for Werner states versus the Werner parameter $v$ for $\theta=0,1,3$. (b) Concurrence $C$ of the pure state $\cos\alpha\ket{00}+\sin\alpha\ket{11}$ versus $\gamma t$ at $\theta=1$ for three values of $\alpha$: the amplitudes differ, but the death time is the same.}\label{fig:init}
\end{figure}

So far the initial state was the Bell pair. The aim of this section is to check which of the results are specific to it. We consider X-type, pure and Werner states, and ask in particular whether the sudden-death time of \Eq{eq:esd} survives. The results are shown in \Fig{fig:init}.

\paragraph*{X-type states.} Let $\rho_0$ be an X state in the detector energy basis with diagonal $(a_0,b_0,c_0,d_0)$ and coherences $z_0=\rho_{00,11}$ and $w_0=\rho_{01,10}$. This class contains Bell-diagonal, Werner and aligned pure states. With $q_j=\rho_{j0,j0}+\rho_{j1,j1}$ denoting Alice's populations, which stay unchanged, the channel $\mathcal E_{\epsilon,p}$ acts as
\begin{align}
\rho_{j1,j1}&\to\epsilon\rho_{j1,j1}+p(1-\epsilon)q_j,\qquad  \nonumber
z_0\to\sqrt\epsilon z_0,\qquad w_0\to\sqrt\epsilon w_0.
\end{align}
The output is again an X state, so its concurrence
\begin{equation}
C=2\max\big[0,\ |z|-\sqrt{bc},\ |w|-\sqrt{ad}\big]
\end{equation}
is explicit (checked on 200 random X states, deviation $<10^{-14}$).

\paragraph*{Pure states.} For the initial state $\cos\alpha\ket{00}+\sin\alpha\ket{11}$ the concurrence is
\begin{equation}
C=\sin2\alpha\,\max\Big[0,\ \sqrt\epsilon-\frac{1-\epsilon}{2\cosh\theta}\Big],
\end{equation}
which has the same threshold as \Eq{eq:esd}. This is an instance of the factorization law for qubit channels,
\begin{equation}
C\big[(\id\otimes\mathcal E)\psi\big]=C(\psi)\,C\big[(\id\otimes\mathcal E)\Phi^+\big],
\end{equation}
shown in Ref.~\cite{konrad2008}. We confirmed the same threshold to five digits for 37 random pure states, including ones not aligned with the energy basis. Hence $t_{\rm ESD}$ is universal for pure states. \Fig{fig:init}(b) illustrates this: the concurrence curves for three different values of $\alpha$ have different heights, but all of them reach zero at the same time.

\paragraph*{Werner states.} For $\rho_W=v\Phi^++(1-v)\id/4$, which is entangled for $v>1/3$, define
\begin{equation}
b=\frac{\epsilon(1-v)}{4}+\frac{p(1-\epsilon)}{2},\qquad
c=\frac12-\frac{\epsilon(1+v)}{4}-\frac{p(1-\epsilon)}{2}.
\end{equation}
The concurrence is then
\begin{equation}
C=\max\big[0,\ v\sqrt\epsilon-2\sqrt{bc}\big].
\end{equation}
Mixedness shortens the lifetime of entanglement. For $a\to\infty$ the threshold $\epsilon^*$ rises from $0.17$ at $v=1$ to $0.76$ at $v=0.4$, as shown in \Fig{fig:init}(a), where the death time falls to zero when $v$ approaches the edge $1/3$ of the entangled region. For smaller acceleration the death time is longer at every $v$ ($\theta=1$ and $3$ in the figure). The factorization law is not claimed for mixed states. For the Werner input the correlation matrix is $v$ times \Eq{eq:T}. Hence the CHSH inequality is violated only for $v^2\epsilon>1/2$ and the CJWR inequality only for $v^2(\epsilon^2+2\epsilon)>1$. Again $p$ does not enter.

\section{Explicit rates and real-time death}\label{sec:rates}
Only the total rate $\gamma$ depends on the field and on the coupling, and so far all results were expressed through the dimensionless time $\gamma t$. The aim of this section is to convert them into real time for two specific probes, and to see how the death time depends on the acceleration. For a massless scalar field with monopole coupling the Wightman function along the trajectory is
\begin{equation}
-\frac{a^2}{16\pi^2}\sinh^{-2}\!\Big[\frac{a(\Delta\tau-i0)}{2}\Big],
\end{equation}
and the standard rates are
\begin{equation}
\gamma_\uparrow=\frac{\lambda^2\Omega}{2\pi(e^{2\theta}-1)},\qquad
\gamma_\downarrow=\frac{\lambda^2\Omega}{2\pi(1-e^{-2\theta})}.
\end{equation}
Their sum and the resulting real-time death time are
\begin{equation}
\gamma_{\rm sc}=\frac{\lambda^2\Omega}{2\pi}\coth\theta,\qquad
t_{\rm ESD}=\frac{4\pi\tanh\theta}{\lambda^2\Omega}\ln\frac1{\sqrt{\epsilon^*}} .
\end{equation}
Writing $t_{\rm ESD}=4\pi^2f(\theta)/(\lambda^2a)$, the function $f$ increases monotonically from $\ln(1+\sqrt2)=0.881$ at $a\to\infty$ to $1$ at $a\to0$ (numerical scan). Hence $\lambda^2a\,t_{\rm ESD}$ lies between $4\pi^2\ln(1+\sqrt2)=34.8$ and $4\pi^2=39.5$ at every acceleration, so $t_{\rm ESD}\propto1/a$ within 12\%. In real time the entanglement thus dies faster with growing acceleration, while the equilibrium population stays Fermi--Dirac; the Bose-like factor $\coth\theta$ enters only through the total rate.

For a Dirac field probed with $\mathcal O=\bar\psi\psi$ the two-point function along the trajectory is proportional to $\sinh^{-6}$, and its Fourier transform is proportional to
\begin{equation}
\frac{\Omega(\Omega^2+a^2)(\Omega^2+4a^2)}{e^{2\theta}-1}
\end{equation}
(we verified the spectral polynomial numerically), so that
\begin{equation}
\gamma_{\rm D}=c_{\rm D}\lambda^2\,\Omega(\Omega^2+a^2)(\Omega^2+4a^2)\coth\theta ,
\end{equation}
with $c_{\rm D}$ a pure number fixed by the field normalization and not determined here. At large $a$ this gives $t_{\rm ESD}\propto a^{-5}$. All results in terms of $\gamma t$ are independent of $c_{\rm D}$. The Markov limit requires $t_{\rm ESD}\gg1/a$, which for the scalar case means $\lambda^2\ll1$.

The same scalar rate gives the real times at which the CHSH and CJWR violations are lost,
\begin{align}
t_{\rm Bell}=\frac{2\pi\ln2\,\tanh\theta}{\lambda^2\Omega},\qquad
t_{\rm steer}=\frac{2\pi\ln(1+\sqrt2)\tanh\theta}{\lambda^2\Omega},
\label{eq:tbellreal}
\end{align}
which are plotted in \Fig[(b)]{fig:hier} together with $t_{\rm ESD}$. At large $a$ both times scale as $1/a$, like $t_{\rm ESD}$. At small $a$ they behave differently: $t_{\rm Bell}$ and $t_{\rm steer}$ tend to the finite values $2\pi\ln2/(\lambda^2\Omega)$ and $2\pi\ln(1+\sqrt2)/(\lambda^2\Omega)$. These values are set by spontaneous emission, which is present also for an inertial detector. In contrast, $t_{\rm ESD}\simeq4\pi^2/(\lambda^2a)$ grows without bound for $a\to0$, since $\epsilon^*\to0$ when $p\to0$. So the loss of the CHSH and CJWR violations is not a signature of the Unruh effect: for the same $\gamma t$ it happens also in the vacuum seen by an inertial detector. The finite-time death of entanglement is such a signature, because it needs $p>0$, that is, a nonzero Unruh temperature.

\begin{figure}[t]\centering
\includegraphics[width=.95\textwidth]{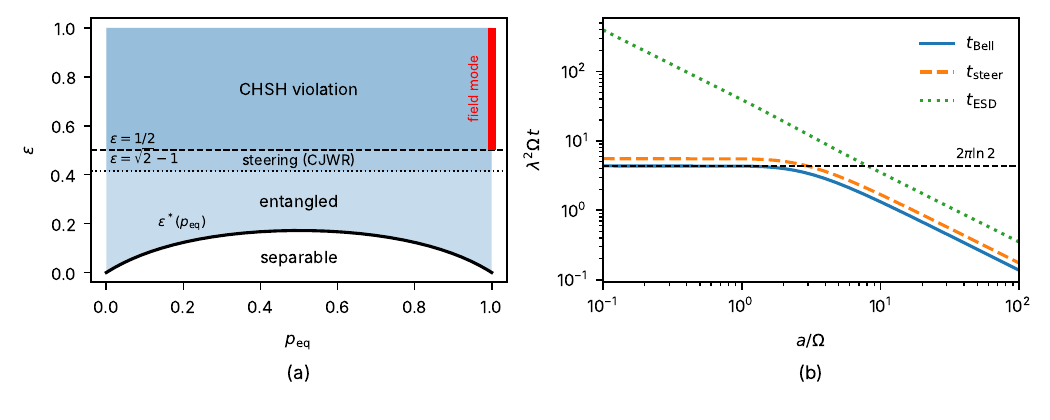}
\caption{Bell nonlocality, steering and entanglement in the GAD family. (a) Regions of $\mathcal E_{\epsilon,p_{\rm eq}}(\Phi^+)$ in the plane of $p_{\rm eq}$ (horizontal axis) and $\epsilon$ (vertical axis): violation of the CHSH inequality ($\epsilon>1/2$), violation of the CJWR steering inequality ($\epsilon>\sqrt2-1$) and entanglement ($\epsilon>\epsilon^*$, \Eq{eq:boundary}). Thick red segment: field-mode channel. (b) Real times $\lambda^2\Omega\,t$ at which the detector pair loses the CHSH violation ($t_{\rm Bell}$), the CJWR violation ($t_{\rm steer}$) and entanglement ($t_{\rm ESD}$), \Eq{eq:tbellreal} and the death time of this section, versus $a/\Omega$ (logarithmic axes, scalar monopole coupling); the dashed line is the limit $2\pi\ln2$ of $t_{\rm Bell}$ at $a\to0$.}\label{fig:hier}
\end{figure}

\section{Conclusions}\label{sec:disc}
The motivation of this work was to decide whether the residual correlation of fermionic modes at infinite acceleration is a consequence of the Unruh effect itself, or of the way the accelerated party is read out. Our results show that it is the second. The standard field-mode description and a two-level detector are two members of one two-parameter GAD family, and they sit at different places in it. The field-mode channel lies on the protected line where the equilibrium population is one, so its entanglement cannot vanish, and we have shown that this follows from Pauli blocking in the one-particle state. A detector that satisfies the KMS condition has a Fermi--Dirac equilibrium population strictly between zero and one half, so it lies in the interior of the family, where the entanglement boundary is nonzero. It follows that the entanglement with the inertial partner dies at a finite time, which we obtained in closed form, for every finite acceleration, while mutual information, discord and classical correlation decay only asymptotically. The death time is the same for every pure initial state, mixed Werner states die earlier, and for a scalar monopole detector the real death time is proportional to the inverse acceleration within 12\%. For the field-mode protocol we gave the full analysis of all three pairs of the tripartite state, including the saturated monogamy bound and the vanishing three-tangle. The direct comparison shows that the detector lies below the field mode in every measure once the dimensionless time exceeds $\ln2$, whereas at shorter times and very large accelerations it can exceed the field-mode values of some measures. Adding Bell nonlocality and steering shows that their thresholds in the GAD family do not depend on the equilibrium population: the detector loses the CHSH and CJWR violations at the fixed dimensionless times $\ln2$ and $\ln(1+\sqrt2)$, also when it is inertial, so that only the finite-time death of entanglement is caused by the Unruh temperature. The field-mode channel violates the CHSH inequality at every finite acceleration and reaches the bound exactly at infinite acceleration, in agreement with the known result that the residual entanglement of accelerated fermions is not nonlocal \cite{friis2011}.

Whether entanglement persists or dies is therefore a statement about the readout. The single-mode field channel is an idealized, time-independent mode projection with finite floors for every measure, whereas a physical two-level probe thermalizes at the rate $\gamma$ and loses its entanglement in finite time. The persistence of field-mode entanglement is not a pathology to be corrected; it follows from Pauli blocking. It should be read as a property of the Unruh-mode state, not as a property of what an accelerated apparatus would register at late times. The discord and classical correlation that remain after the entanglement has died show that useful correlations can survive even when entanglement cannot. The temperature independence of the classical correlation read from the detector, and the real-time scaling of the death time, are predictions specific to the detector protocol: they depend on the coupling and the gap but not on any field-mode convention.

\paragraph*{Limitations.} (i) The detector analysis is weak-coupling and Markovian, the constant $c_{\rm D}$ for a Dirac probe is not fixed, and finite switching times and detector size are ignored. (ii) Only a single Rindler frequency is treated, in the single-mode approximation; the role of the choice of Unruh modes \cite{bruschi2010} is not studied here. (iii) The initial states are X-type, pure, or Werner; general mixed states with arbitrary orientation were not analyzed, and the factorization law is used only for pure states. (iv) The comparison identifies $\Omega=\omega$; for $\Omega\neq\omega$ only $p=p(\Omega/a)$ changes. (v) The inaccessible sector, that is, the tripartite analysis with six discords, is physically meaningful only for the field-mode protocol; for the detector the environment is the field, and no finite-dimensional tripartite accounting is available. (vi) The field-mode discords are the usual qubit-encoded values and are not restricted by parity superselection; the parity-allowed values were given in \Sec{sec:fdisc}. (vii) The CHSH and CJWR boundaries do not depend on $p_{\rm eq}$, so for the detector only the finite-time death of entanglement depends on the Unruh temperature. Both tests are sufficient conditions only: a state may still violate other Bell inequalities, or be steerable with more measurements, after the times at which the violations found here are lost. We use the CHSH inequality because it is the standard test in this field \cite{friis2011}, and the CJWR inequality because it is a simple steering test with three spin measurements on each side. Extending the detector protocol beyond the Markov regime, to finite interaction times and to non-X initial states, is a natural continuation.

\section*{Data availability statement}
This manuscript has no associated data. All results follow from the formulas given in the text; the numerical scripts used for the checks are available from the authors on reasonable request.

\bibliography{refs}

\end{document}